\documentclass[aps,prl,reprint,superscriptaddress,amsmath,amssymb,floatfix]{revtex4-2}
\usepackage{graphicx,bm,hyperref}
\hypersetup{hidelinks}
\begin{document}
\title{Observation of Janus Bound States in the Continuum}
\author{Keren Wang}
\affiliation{College of Physics, Sichuan University, Chengdu 610064, China}
\author{Jing Du}
\affiliation{College of Physics, Sichuan University, Chengdu 610064, China}
\author{Peijuan Dai}
\affiliation{College of Physics, Sichuan University, Chengdu 610064, China}
\author{Jiaqi Miao}
\affiliation{School of Optoelectronic Science and Engineering, Soochow University, Suzhou 215006, China}
\author{Chengfeng Xie}
\affiliation{College of Physics, Sichuan University, Chengdu 610064, China}
\author{Chuan Zhou}
\affiliation{College of Physics, Sichuan University, Chengdu 610064, China}
\author{Kaili Sun}
\affiliation{Department of Electrical and Computer Engineering, National University of Singapore, Singapore 117583, Singapore}
\author{Hao Zhou}
\affiliation{College of Electronics and Information Engineering, Sichuan University, Chengdu 610064, China}
\author{Guoliang Deng}
\affiliation{College of Electronics and Information Engineering, Sichuan University, Chengdu 610064, China}
\author{Zhanghua Han}
\email{zhan@sdnu.edu.cn}
\affiliation{Shandong Provincial Key Laboratory of Light Manipulation and Applications, School of Physics and Opto-Electronics, Shandong Normal University, Jinan 250358, China}
\author{Xin Hu}
\email{huxin@suda.edu.cn}
\affiliation{School of Optoelectronic Science and Engineering \& Collaborative Innovation Center of Suzhou Nano Science and Technology, Soochow University, Suzhou, China}
\affiliation{Jiangsu Key Laboratory of Flexible Optoelectronics and Micro-Nano Manufacturing, Soochow University, Suzhou, China}
\author{Wei Wang}
\email{w.wang@scu.edu.cn}
\affiliation{College of Physics, Sichuan University, Chengdu 610064, China}
\begin{abstract}
Janus photonics enables distinct control of light on opposite sides of a single optical surface. Extending this two-sided control to momentum-space topology, Janus bound states in the continuum support polarization vortices with different topological charges on their two sides. Yet experimental observation has not yet been demonstrated, hindered by demanding structural designs and the challenge of characterizing both radiation fields. Here we report the first experimental observation of Janus bound states in the continuum in a simple silicon grating on a sapphire substrate. Using two-sided polarization-resolved imaging, we directly resolve opposite air- and substrate-side polarization windings around a common dark center. We further chart a broad Janus phase diagram across grating geometries and show on the Poincar\'e sphere that, while Stokes trajectories remain intrinsic, the assigned windings and phase boundaries shift with the projection gauge. Our results establish a practical platform for accessing Janus polarization vortices, exploring two-sided topological transitions, and engineering asymmetric radiation.
\end{abstract}
\maketitle

\begin{figure}[t]
\centering\includegraphics[width=\columnwidth]{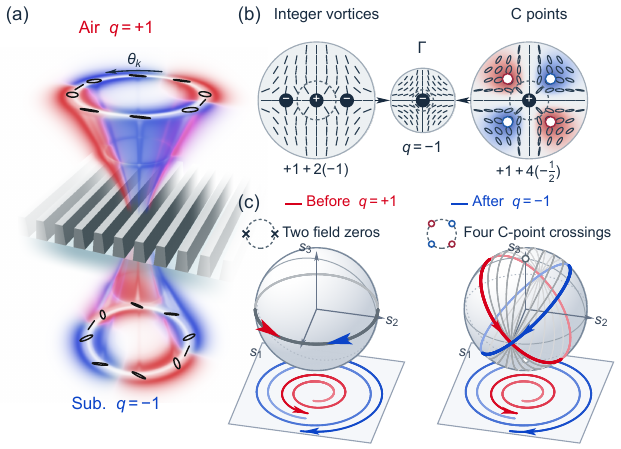}
\caption{Janus polarization vortices and topological charge reversal. (a) Opposite polarization windings and circular-polarization (chirality) shading on the air and substrate sides of a grating. (b) Charge reversal driven by the merging of integer vortices or C points at $\Gamma$. (c) Corresponding Poincar\'e-sphere trajectories, with gray curves showing intermediate states.}
\label{fig:concept}
\end{figure}

\begin{figure}[t]
\centering\includegraphics[width=\columnwidth]{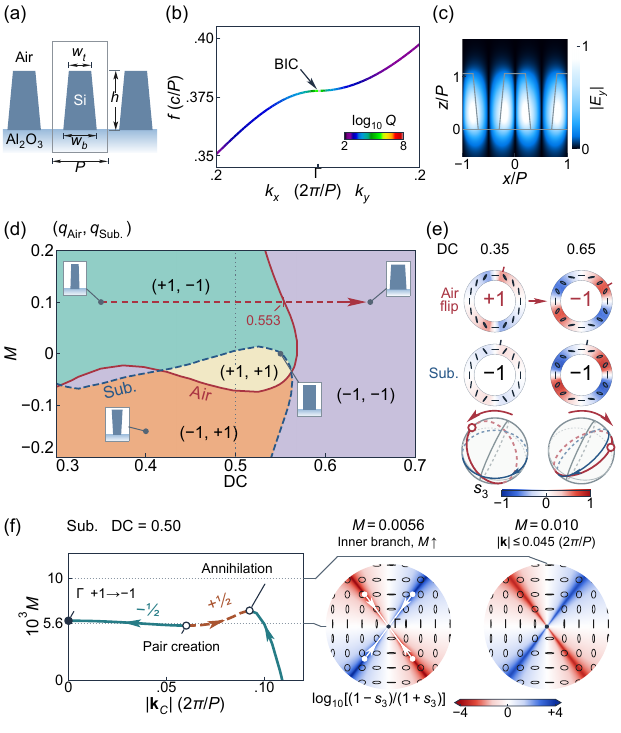}
\caption{Janus topology in a silicon grating on a sapphire substrate. (a--c) Grating geometry, calculated band colored by radiative $Q$, and zone-center field distribution. (d) Simulated topological phase map versus duty cycle $\mathrm{DC}$ and taper $M$. (e) Polarization textures and Poincar\'e-sphere trajectories across the marked air-side transition. (f) Substrate-side C-point evolution and merging at $\Gamma$, with logarithmic coloring highlighting the C points.}
\label{fig:phase}
\end{figure}

\begin{figure}[t]
\centering\includegraphics[width=\columnwidth]{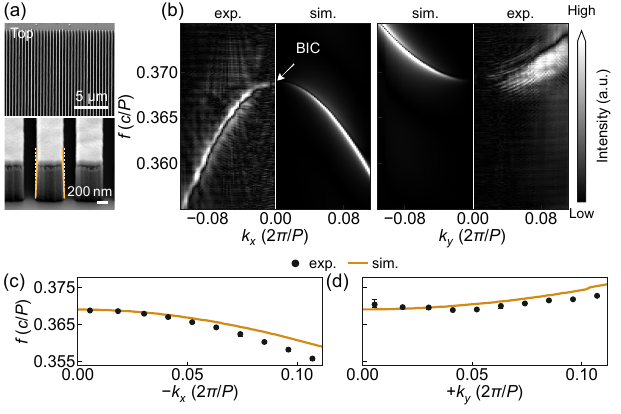}
\caption{Experimental dispersion of the Janus resonant band. (a) Top- and tilted-view electron micrographs of the fabricated grating. (b) Background-subtracted spectra for experiment and simulation under the same polarization configurations ($\mathrm{V}\!\to\!\mathrm{D}$ along $k_x$, $\mathrm{H}\!\to\!\mathrm{D}$ along $k_y$), with the white arrow marking the simulated BIC at $\Gamma$. (c,d) Extracted resonance frequencies and simulated dispersion revealing opposite curvatures around the saddle point.}
\label{fig:dispersion}
\end{figure}

\begin{figure*}[t]
\centering\includegraphics[width=\textwidth]{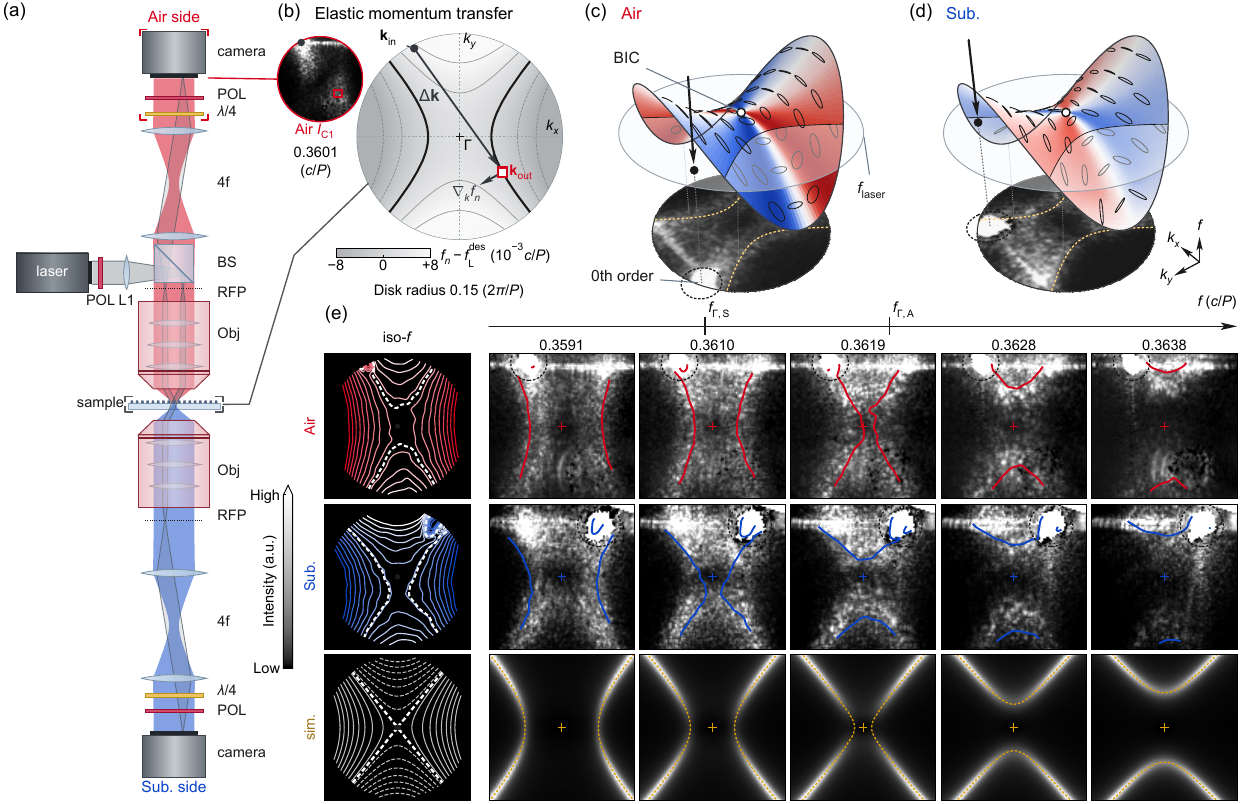}
\caption{Two-sided imaging of the resonant isofrequency contours. (a) Air-side single-momentum excitation and two-sided collection. (b) Momentum-transfer diagram linking the incident beam to off-axis scattering. (c,d) Simulated band colored by $s_3$ (red positive, blue negative) above measured air- and substrate-side scattering. (e) Isofrequency contours across the saddle frequency on clipped grayscale maps; red, blue, and dashed gold curves mark measured air, measured substrate, and simulated contours, respectively.}
\label{fig:imaging}
\end{figure*}

\begin{figure*}[t]
\centering\includegraphics[width=\textwidth]{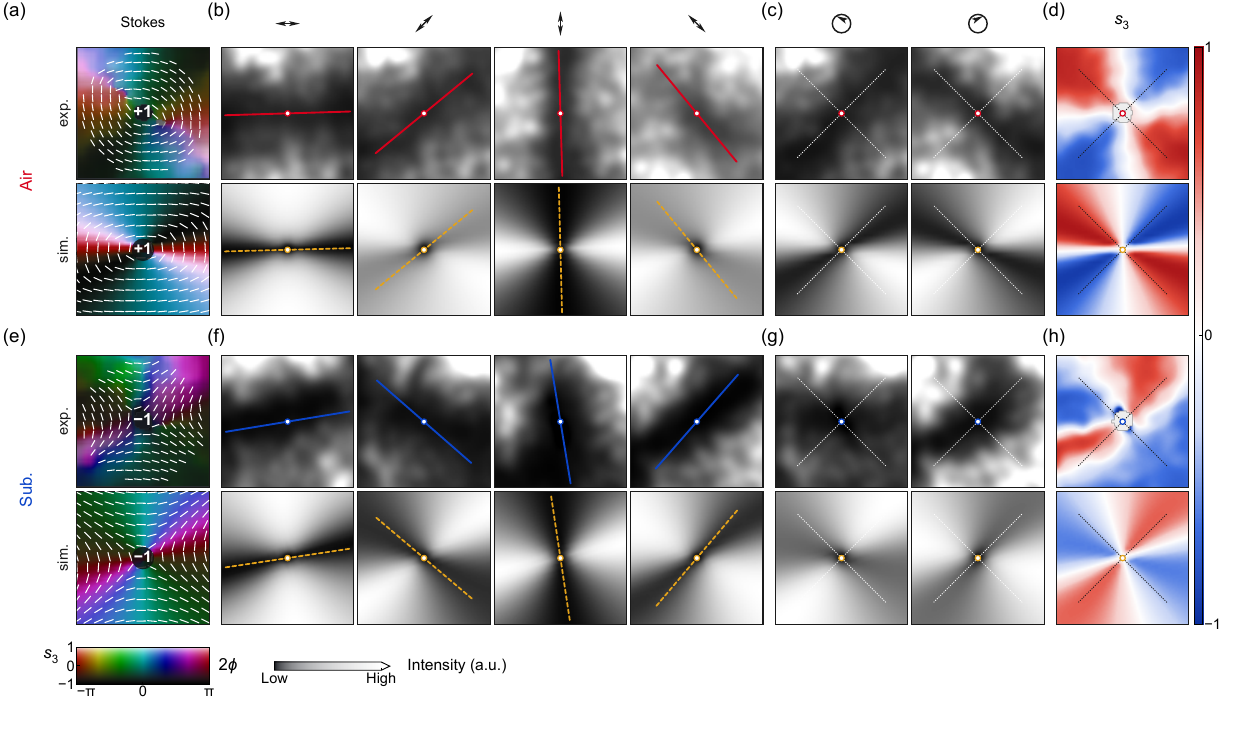}
\caption{Experimental observation of Janus polarization vortices, comparing measured and simulated textures on the air and substrate sides. (a,e) Polarization maps combining azimuth and circular polarization, brightness-weighted by open-channel intensity, with the topological charge marked at each dark center. (b,f) Linear projections (clipped for visibility) and polarization axes. (c,g) Circular projections. (d,h) Circular-polarization textures.}
\label{fig:texture}
\end{figure*}

\textit{Introduction.}---Controlling light differently on opposite sides of an optical surface provides a powerful degree of freedom for photonic design and lies at the heart of Janus photonics. Breaking vertical symmetry between the two sides enables directional coupling and emission while retaining optical access to both~\cite{zhou_perfect_2016,yin_observation_2020,zhuang_topological_2024,yin_topological_2023,wang_high-q-chiral_2025}. Meanwhile, bound states in the continuum (BICs) and their radiative counterparts underpin diverse resonant metasurfaces, linking strong field confinement with nonlocal momentum-space control~\cite{HUANG20231,sun_high-q_2024,do_review_2026} and enabling tailored high-$Q$ emission and wavefront engineering~\cite{wang_anomalous_2026,wang_high-q_2025,wang_cavity-assisted_2026,sun_exploiting_2024}. Merging such two-sided control with photonic BICs becomes particularly intriguing when these resonances carry momentum-space polarization singularities. Many photonic BICs are surrounded by far-field polarization vortices whose integer topological charges measure the winding of the polarization axis~\cite{hsu_observation_2013,zhen_topological_2014,zhang_observation_2018,doeleman_experimental_2018}, and analogous singularities also arise at band degeneracies and beyond periodic lattices~\cite{chen_observing_2019,che_polarization_2021,zhao_emergence_2023}. When the two radiation half-spaces acquire distinct polarization charges, a single bound state takes on a Janus character~\cite{kang_janus_2025}, with radiation vanishing at the BIC momentum yet emerging with distinct polarization textures on its two sides.

Recent theoretical studies have explored several mechanisms to construct and enrich such Janus BICs. In the original proposal, circular-polarization singularities are driven toward a zone-center BIC on one side while a different topological charge is preserved on the other~\cite{kang_janus_2025}, and subsequent theory shows that charge flips can occur at distinct geometric parameters in the two radiation channels of a single-layer lattice~\cite{lee2026}. Alternative routes exploit refractive-index detuning, structural shear, non-Hermiticity, or magnetic control~\cite{zuo_janus_2025,ji_janus_2025,song_parity-time-symmetry-induced_2025,yue_magnetically_2026}, while accessing both radiation fields has inspired proposals for chiral Janus BICs~\cite{yin_janus_2025}, asymmetric charge pairs~\cite{ma_janus_2026}, and high-order Janus BICs assisted by unidirectional guided resonances~\cite{su_janus_2026}. Realizing Janus BICs experimentally, however, requires a practical vertically asymmetric structure and an optical scheme that resolves weak resonant radiation on both sides despite fabrication variations, optical backgrounds, and finite losses; consequently, their two-sided topology has not yet been observed.

Here we report, to our knowledge, the first experimental observation of Janus BICs and investigate their two-sided polarization vortices in a simple silicon grating on a sapphire substrate. Full-wave simulations map a broad Janus topological phase supporting opposite air- and substrate-side charges and reveal how geometric tuning drives side-selective reversals via merging C points. After mapping the grating's resonant dispersion, we build on resonant pumping and momentum-space scattering~\cite{yin_observation_2020} to image the scattered polarization textures on both sides. The measured polarization axes wind oppositely around the common dark center while the circular component alternates across four lobes. Analyzing these Stokes trajectories on the Poincar\'e sphere further clarifies how the assigned windings and phase boundaries depend on the projection gauge. Together, these results establish an accessible experimental platform for exploring two-sided momentum-space topology and enable side-selective control of polarization singularities and structured radiation in Janus photonics.

\textit{Results.}---To illustrate the two-sided topology of a Janus BIC, Fig.~1(a) depicts opposite polarization windings around the same BIC momentum on the air and substrate sides, with red and blue shading marking opposite optical chirality ($s_3$). Because far-field polarization strips away both absolute intensity and global phase, the normalized Stokes vector on the Poincar\'e sphere provides the most natural geometric representation of a momentum-space polarization field. Assigning a scalar topological charge then projects this spherical texture onto a plane, which requires choosing a projection gauge. In the conventional equatorial projection gauge~\cite{zhen_topological_2014,hsu2017polarization}, projecting onto the $(s_1,s_2)$ plane defines the polarization orientation $\phi=\tfrac12\arg(s_1+i s_2)$ and the charge on each side as
\begin{equation}
q=\frac{1}{2\pi}\oint_{\mathcal C}d\phi,
\label{eq:ellipse-axis-charge}
\end{equation}
where $\mathcal C$ is a closed, counterclockwise loop around $\Gamma$ with the same in-plane orientation as $\phi$, avoiding radiation and projection zeros.

From this geometric perspective, topological charge reversal of a BIC falls into two distinct classes, as illustrated in Fig.~1(b). The first proceeds via merging of intrinsic radiation zeros. In a vertically mirror-symmetric parent grating, reflection locks both sides to equal charges, so tuning the duty cycle brings two off-axis integer BICs ($q=-1$) into the central $+1$ vortex, flipping $q$ to $-1$ on both sides simultaneously and reshaping the high-$Q$ landscape~\cite{jin_topologically_2019,kang_merging_2021,kang_merging_2022,lee_merging_2023,wang2026unifiedtopologicaldynamicsmerging}. Because radiation vanishes identically in both channels at these off-axis BICs, this integer-merging transition is gauge-invariant. The second class, by contrast, is governed by gauge-selected half-integer projection zeros and underlies Janus charge reversal. Breaking vertical mirror symmetry opens each off-axis radiation zero and splits it into two opposite-handed half-integer singularities of charge $-\tfrac12$ on each side~\cite{liu_circularly_2019,yoda_generation_2020,wan_topologically_2022,ni_three-dimensional_2024,huang_evolution_2025,li_high-q_2025}. In the conventional equatorial projection gauge, these zeros are circularly polarized C points, directly explaining why half-integer charges and one-sided Janus reversals are tied to optical chirality. Freed from mirror reflection, a C-point quartet can merge at $\Gamma$ on one side while its counterpart moves away, reversing only that side via $+1+4(-\tfrac12)=-1$ (Supplemental Material, Sec.~I~\cite{janussupplement}). Figure~1(c) further shows how these two classes trace distinct Stokes trajectories along $\mathcal C$ on the Poincar\'e sphere. When an intrinsic radiation zero crosses the loop, the polarization state itself is undefined. By contrast, when a C point crosses it, the trajectory passes through a circularly polarized state on the $s_3$ axis where $(s_1,s_2)$ vanishes and the polarization axis becomes ill-defined, allowing the projected winding in Eq.~\eqref{eq:ellipse-axis-charge} to change while radiation remains bright.

Having established the geometric mechanism behind one-sided charge reversal, we now realize Janus BICs in a fully etched silicon grating on a substrate [Fig.~2(a)] with period $P$, height $h$, and bottom and top widths $w_b$ and $w_t$. We parametrize the cross section by duty cycle $\mathrm{DC}=(w_b+w_t)/(2P)$ and taper $M=(w_b-w_t)/(w_b+w_t)$, expressing wave vectors and frequencies in units of $2\pi/P$ and $c/P$. The calculated band supports a zone-center BIC, as indicated by its diverging radiative $Q$ and field distribution in Figs.~2(b) and 2(c), whose symmetry suppresses radiation~\cite{sun_infinite-q_2023,jiang_general_2023,zhang_perturbation_2025}. To uncover the phase nature of Janus BICs across structural parameters, we map the two-sided topological phases in Fig.~2(d) over the $(\mathrm{DC}, M)$ plane.

In the conventional equatorial projection gauge, Fig.~2(d) assigns a charge pair $(q_{\rm air},q_{\rm sub})$ to each geometry, complementing global phase diagrams of radiation singularities~\cite{OPTICA.466190}. Because silicon's high refractive index strongly confines the mode within the grating ridges, sidewall taper $M$ provides the primary control over vertical asymmetry and the two-sided radiation phases~\cite{liu_switchable_2023,sun_structured_2026}, whereas the lower-index substrate introduces a global distortion and mild asymmetry about $M=0$ relative to a substrate-free grating. Complementary substrate-free and variable-index maps separate these two contributions and show how the Janus phase boundaries emanate from the parent integer-BIC merging points at $M=0$ before shifting off-axis with the substrate (Supplemental Material, Secs.~I and~II~\cite{janussupplement}). Rather than occurring at isolated parameters, the $(+1,-1)$ Janus phase spans a broad region in both duty cycle and taper, ensuring tolerance to fabrication variations. Along $M=0.10$, increasing $\mathrm{DC}$ crosses the air-side boundary from $(+1,-1)$ to $(-1,-1)$ as four $-\tfrac12$ C points merge at $\Gamma$ near $\mathrm{DC}=0.553$ [Fig.~2(e)]. Along $\mathrm{DC}=0.50$, increasing $M$ crosses the air- and substrate-side boundaries sequentially, first via a $+\tfrac12$ air-side quartet near $M=-0.071$ and then via the substrate-side quartet tracked in Fig.~2(f) near $M=0.0059$. This $(-1,+1)\to(+1,+1)\to(+1,-1)$ path links opposite Janus phases via an equal-charge regime, while each boundary intersection joins all four $(\pm1,\pm1)$ domains (Supplemental Material, Sec.~II~\cite{janussupplement}).

To observe this Janus charge pair, we fabricate the silicon-on-sapphire grating shown in Fig.~3(a) and locate the resonant band via momentum-space spectroscopy, which directly accesses the dispersion and polarization of radiative modes~\cite{zhang_momentum-space_2021}. As seen in Fig.~3(b), polarization-resolved angular spectra along the two principal momentum directions reveal a resonant band whose linewidth narrows and fades toward $\Gamma$, consistent with suppressed radiative leakage near the calculated BIC. After aligning the simulated and measured band frequencies at $\Gamma$ (Supplemental Material, Secs.~III and~IV~\cite{janussupplement}), experiment and simulation agree closely, curving upward along one momentum axis and downward along the other to form a saddle point at $\Gamma$ [Figs.~3(c) and 3(d)]. This saddle-point dispersion provides a clear signature for identifying the same band on both sides.

As sketched in Fig.~4(a), we then focus illumination onto a single point in the objective pupil, exciting the grating from the air side with a nearly collimated beam of selected in-plane momentum. The directly reflected and transmitted beams stay confined to a localized zero-order spot, while scattering transfers momentum at the excitation frequency into off-axis arcs tracing the isofrequency contours [Fig.~4(b)]. Because the saddle dispersion causes these contours to open along orthogonal directions below and above the saddle frequency, tracking them across the saddle point identifies the band on each side. Selecting the incident momentum separately for each arm, we find that the measured arcs in Figs.~4(c)--4(e) switch their opening axis on both sides as in simulation, linking both collection arms to the same resonant band.

Having identified the band in both arms, we reconstruct the outgoing Stokes parameters around the dark center from linear and circular projections. As shown in Figs.~5(a) and 5(e), the measured polarization maps agree with simulations on both sides. Specifically, the linear projections in Figs.~5(b) and 5(f) resolve the polarization orientations surrounding the dark center, while the circular projections reveal a clean four-lobe texture of alternating handedness on each side [Figs.~5(c), 5(d), 5(g), and 5(h)]. Following the axes around a closed loop yields $+2\pi$ on the air side and $-2\pi$ on the substrate side in each camera frame ($q=+1$ and $-1$). These opposite windings persist across different loop radii, center shifts, and angular steps (Supplemental Material, Sec.~IV~\cite{janussupplement}).

\textit{Conclusion and Discussion.}---The windings in Fig.~5 follow the conventional equatorial projection gauge~\cite{zhen_topological_2014,zhang_observation_2018}, whereas the original construction maps elliptical radiation onto a linear vector through a phase projection set by direct scattering~\cite{hsu2017polarization}. Unlike circular handedness defined relative to the propagation direction~\cite{sun_janus_chirality_2026}, this polarization winding is invariant under reversing the viewing direction (Supplemental Material, Sec.~IV~\cite{janussupplement}). On the Poincar\'e sphere, the Stokes trajectories and common radiation zero are intrinsic, whereas scalar charge pairs and Janus phase boundaries depend on the chosen projection plane. Rotating that plane leaves the trajectories unchanged yet transforms the measured charge pair in Fig.~5 from $(+1,-1)$ to $(-1,+1)$ (Supplemental Material, Sec.~V~\cite{janussupplement}), linking these projections to vectorial topological charge~\cite{zhang2026vectorial}. Changing the grating geometry instead modifies the eigenfield itself and can yield a charge-free BIC~\cite{li2026chargefree}. Furthermore, although rotating the gauge shifts the projection zeros reaching $\Gamma$ and the Janus phase boundaries, in the symmetric parent grating they stay anchored at the gauge-invariant integer-BIC merging points (Supplemental Material, Sec.~V~\cite{janussupplement}). Viewing Janus transitions as emerging from such higher-order critical zeros may connect them to the broader dynamics and criticality of BICs~\cite{wang2026globalframeworkdynamicscriticality}.

In conclusion, we report the first experimental observation of Janus BICs in a simple silicon grating on a substrate. Two-sided polarization imaging resolves opposite polarization-axis windings around a common dark center, while phase mapping and Poincar\'e-sphere analysis chart broad Janus domains and their gauge dependence. Extending two-sided topological control to a monolithic grating offers a route to side-selective Janus transitions, asymmetric wavefronts~\cite{wang_generating_2020}, chiral emission~\cite{zhang_chiral_2022}, and multifunctional Janus photonic devices~\cite{chen_directional_2020}.

\begin{acknowledgments}
We thank Prof.~Yuri Kivshar for insightful discussions, valuable suggestions, and encouragement of this work. This work was supported by the National Natural Science Foundation of China (Grant No.~12274269) and the Natural Science Foundation of Sichuan Province (Grant No.~2024NSFSC0460).
\end{acknowledgments}
\bibliography{references}
\end{document}